\documentclass[prd,twocolumn,floatfix,nofootinbib]{revtex4}
\usepackage{amssymb}
\usepackage{amsmath}
\usepackage{graphicx,subfigure,color,dcolumn,booktabs,bm}
\usepackage{longtable,lscape}
\usepackage{txfonts}
\usepackage{overpic}
\usepackage{indentfirst}
\usepackage{cases}
\usepackage{multirow}
\usepackage{ulem}
\usepackage{enumerate}
\usepackage[colorlinks,
            citecolor=blue,
            anchorcolor=red,
            menucolor=red,
            linkcolor=red,
            filecolor=red,
            runcolor=red,
            urlcolor=blue,
            frenchlinks=false]{hyperref}

\allowdisplaybreaks
\begin{document}

\title{Radial node effects in open-flavor decays of charmonium in the $^3P_0$ model}

\author{Wen-Xuan Zhang$^{1,2,3,4}$}
\email{zhangwx89@outlook.com}
\author{Si-Qiang Luo$^{1,2,3,4}$}
\email{luosq15@lzu.edu.cn}
\affiliation{$^1$School of Physical Science and Technology, Lanzhou University, Lanzhou 730000, China \\
$^2$Lanzhou Center for Theoretical Physics, Key Laboratory of Theoretical Physics of Gansu Province,
Key Laboratory of Quantum Theory and Applications of MoE,
Gansu Provincial Research Center for Basic Disciplines of Quantum Physics, Lanzhou University, Lanzhou 730000, China\\
$^3$MoE Frontiers Science Center for Rare Isotopes, Lanzhou University, Lanzhou 730000, China\\
$^4$Research Center for Hadron and CSR Physics, Lanzhou University and Institute of Modern Physics of CAS, Lanzhou 730000, China}

\begin{abstract}
A $^3P_0$ open-flavor partial width depends on an initial radial function that the decay does not fix. Four radial functions are compared in this work: a Gaussian expansion $\psi_{\mathrm{G}}$, a harmonic-oscillator expansion $\psi_{\mathrm{H}}$, and two single oscillators $\psi_{\mathrm{S}}(\beta_{R})$ and $\psi_{\mathrm{S}}(\beta_{\mathrm{rms}})$. The $\psi_{\mathrm{G}}$ and $\psi_{\mathrm{H}}$ solve the screened Godfrey--Isgur Hamiltonian, with $\psi_{\mathrm{H}}$ at $\beta=0.30~\mathrm{GeV}$ and $N_{\max}=32$, where the mass and radius agree through $8S$. The single oscillators $\psi_{\mathrm{S}}(\beta_{R})$ and $\psi_{\mathrm{S}}(\beta_{\mathrm{rms}})$ are fixed from the root-mean-square radius of the Gaussian expansion. Through $8S$ in the six ground channels, $\psi_{\mathrm{H}}$ agrees with $\psi_{\mathrm{G}}$, and the oscillator widths shift with the level and the channel. With the final states held fixed, the shifts come primarily from the radial nodes of the initial function. The node enters the width through the decay kernel $K_{LS}(r)$, the Fourier--Bessel transform of the partial-wave factor, and a node changes the width only where the kernel has weight. On $n^3S_1\to D\bar{D}^{*}$ the weight has fallen by about $2~\mathrm{fm}$, so the first node is compared with $r_{98}$, which encloses $98\%$ of the weight, and with $r^{\mathrm{zero}}_{1}$, where the kernel first vanishes. Within $r_{98}$ the node changes the behavior of the amplitude, and its position relative to $r^{\mathrm{zero}}_{1}$ decides the final value of the decay width. The same analysis of the node on the decay kernel can be repeated for another potential or another $^3P_0$ operator.
\end{abstract}

\maketitle

\section{Introduction}
\label{sec:introduction}

The $^3P_0$ model, also known as the quark pair creation (QPC) model, is a standard method for open-flavor strong decay widths~\cite{Micu:1968mk,LeYaouanc:1973prd,LeYaouanc:1977plb}. It is widely applied to charmonium decay and state assignment~\cite{Barnes:2003vb,Barnes:2005pb,Yang:2010prd,He:2014xna,Chen:2016epjc,Gui:2018xkw,Yu:2018cpc,Xiao:2018iez,Wang:2019mhs,Wang:2020prx,Duan:2020tsx,Duan:2021prd,Ahmad:2025prd,Ahmad:2025hcr}. A $^3P_0$ width depends on the initial radial function, and the decay channel does not fix that choice. Arbitrary choices give very inconsistent widths, and the difference is a large uncertainty in the calculated width and in the assignment of the state. Although a numerical radial function is the most accurate, the origin of the difference should still be analyzed systematically. That analysis identifies the radial node effect, and the same comparison can be repeated for another potential or another $^3P_0$ operator.

The $^3P_0$ model is widely applied to charmonium, to bottomonium, and to heavy baryons. Higher charmonia are described by numerical eigenfunctions of a screened potential~\cite{Wang:2019mhs,Duan:2021prd,Hao:2020epjc,Gui:2018xkw,Wang:2020prx}. An oscillator is kept only for the final state in one of these calculations~\cite{Gui:2018xkw}. Bottomonium above the open-bottom threshold, and the higher bottomonium spectrum, are treated in the same model~\cite{Godfrey:2015dia,Wang:2018rjg}. Singly heavy baryons, both charmed and bottom, are treated by the same strong decay~\cite{Chen:2016iyi,Chen:2017gnu,Chen:2017aqm,Luo:2019qkm,Chen:2018orb,Chen:2018vuc,Chen:2019ywy,Luo:2021dvj,Luo:2023sra}. Strange quarkonia, charmed-strange mesons, and open-charm and open-bottom mesons are included as well~\cite{Barnes:2003strange,Song:2015nia,Ferretti:2018prd}. For these systems, vacuum pair creation and flux-tube breaking reduce to one operator once the pair-creation strength $\gamma$ is fixed~\cite{Micu:1968mk,LeYaouanc:1973prd,LeYaouanc:1977plb,Kokoski:1987prd}. A microscopic pair-creation amplitude with scalar confinement and one-gluon exchange stays close in many channels and differs in some~\cite{Ackleh:1996prd}. This $\gamma$ can be scaled with the heavy-quark mass~\cite{Segovia:2012zz}, and in the heavy-quark limit it is matched to a lattice string-breaking rate~\cite{Bruschini:2025prd}. The same states are also studied with Bethe--Salpeter and Salpeter wave functions combined with a $^3P_0$ operator~\cite{Wang:2022bs,Wang:2017epjc,Ke:2026salpeter}, with three-body final states in an extended pair-creation model~\cite{Weng:2019prd}, and with coupled-channel mass shifts that use the $^3P_0$ vertex~\cite{Man:2024mvl}. A relativistic Bethe--Salpeter decay formula is used to determine $\gamma$~\cite{Rui:2026epjc}. Coupled-channel mass shifts are also evaluated in the Cornell model~\cite{Eichten:2006prd}. For one assignment, the width still moves with the radial function. One oscillator gives a $\chi_{c0}(2P)$ width of $47$, $1$, $12$, and $48~\mathrm{MeV}$ at $\beta=0.4$, $0.5$, $0.6$, and $0.7~\mathrm{GeV}$, while the numerical functions give $23~\mathrm{MeV}$~\cite{Duan:2020tsx}. Near the $\Upsilon(4S)$, the Gaussian expansion and an oscillator differ by about a factor of two in the open-flavor width~\cite{Lu:2016mbb}.

The node effect has already been examined in momentum space. The overlap for $\chi_{c0}(2P)$ is split at the node, and the position of the node changes the width~\cite{Duan:2020tsx}. The radial nodes of $\psi(4415)$ were earlier found to make the decay amplitude vanish at certain momenta of the outgoing charmed mesons~\cite{LeYaouanc:1977narrow}. What they leave out is that the width is also changed by the spectroscopic model, which determines the wave function, by the form of the $^3P_0$ operator, by an $S$--$D$ mixing angle, by coupled-channel effects, and by the assignment of the state. A systematic analysis of the node effect has to hold these fixed and compare only the radial function. Additionally, the analysis in coordinate space is more intuitive than the one in momentum space.

To isolate it, one screened Hamiltonian for charmonium and one set of nodeless final-state functions are held fixed, and $\gamma$ is calibrated for each initial function by the decay $\psi(3770)\to D\bar{D}$. Four radial functions enter the comparison: a Gaussian expansion $\psi_{\mathrm{G}}$~\cite{Zhang:2026yif}, a harmonic-oscillator expansion $\psi_{\mathrm{H}}$~\cite{Godfrey:1985xj}, and two single oscillators $\psi_{\mathrm{S}}(\beta_{R})$ and $\psi_{\mathrm{S}}(\beta_{\mathrm{rms}})$. The charmonium spectrum has already been computed with the Gaussian expansion in Ref.~\cite{Zhang:2026yif}. The harmonic-oscillator expansion only has to reproduce that spectrum, which yields an accurate numerical radial function. Of the two single oscillators, $\psi_{\mathrm{S}}(\beta_{\mathrm{rms}})$ uses the scale fixed in Refs.~\cite{Godfrey:2015dia,Close:2005se} so that the oscillator has the root-mean-square radius of the potential-model state. $\psi_{\mathrm{S}}(\beta_{R})$ uses the inverse of that radius, as defined in Ref.~\cite{Luo:2023sra}. In this work the primary difference among the four calculations is the radial function. It is then appropriate to examine the systematic node effect on the width.

This work is structured as follows. In Sec.~\ref{sec:basis}, we specify the screened Hamiltonian, the $^3P_0$ decay, and the four radial functions. Sec.~\ref{sec:scan} determines where $\psi_{\mathrm{H}}$ still has the mass and the radius of $\psi_{\mathrm{G}}$. Sec.~\ref{sec:widths} presents the partial widths in the six ground channels. Sec.~\ref{sec:nodes} places the first node on the decay kernel, on which the node position decides the width. A summary of conclusions is given in Sec.~\ref{sec:conclusion}.

\section{Hamiltonian and $^3P_0$ decay}
\label{sec:basis}

The masses are eigenvalues of the screened Godfrey--Isgur Hamiltonian~\cite{Godfrey:1985xj,Zhang:2026yif},
\begin{equation}
H = \sum_{i}\sqrt{\mathbf{p}_{i}^{2}+m_{i}^{2}}
+\sum_{i<j}\bigl(V_{ij}^{\mathrm{Coul}}+V_{ij}^{\mathrm{conf}}+V_{ij}^{\mathrm{cont}}+V_{ij}^{\mathrm{so}}+V_{ij}^{\mathrm{tens}}\bigr),
\label{eq:ham}
\end{equation}
where the confinement, before the Gaussian smearing, takes a screened form~\cite{Li:2009screened},
\begin{equation}
V^{\mathrm{conf}}(r)=\frac{b}{\mu}\bigl(1-e^{-\mu r}\bigr)+c,
\label{eq:screen}
\end{equation} 
and thus accounts for the unquenched effects in higher radial excitations.
Each interaction is then folded with the Gaussian smearing of that model.
The mass of charm quark is \(m_c=1.805~\mathrm{GeV}\) and the screening scale is \(\mu=0.144~\mathrm{GeV}\), with the remaining parameters taken from the same fit~\cite{Zhang:2026yif}. The parameter set is then used for spectrum and for the numerical radial wave functions.

Open-flavor decays are evaluated in the $^3P_0$ model~\cite{Micu:1968mk,LeYaouanc:1973prd,LeYaouanc:1977plb}, where a light quark--antiquark pair is created from the vacuum with \(J^{PC}=0^{++}\). The transition operator is
\begin{equation}
\begin{split}
\hat{\mathcal{T}}&=-3\gamma\sum_{m}\langle 1\,m;1\,{-}m|0\,0\rangle
\int d^{3}\mathbf{p}_{i}\,d^{3}\mathbf{p}_{j}\,
\delta^{3}(\mathbf{p}_{i}+\mathbf{p}_{j})\\
&\times\mathcal{Y}_{1}^{m}\!\Bigl(\frac{\mathbf{p}_{i}-\mathbf{p}_{j}}{2}\Bigr)
\,\omega_{0}\,\phi_{0}\,\chi_{1,-m}\,
b_{i}^{\dagger}(\mathbf{p}_{i})\,d_{j}^{\dagger}(\mathbf{p}_{j}),
\end{split}
\label{eq:t3p0}
\end{equation}
where \(\omega_{0}\), \(\phi_{0}\), and \(\chi_{1,-m}\) are the color-singlet, flavor-singlet, and spin-triplet wave functions of the created pair, and \(\mathcal{Y}_{1}^{m}(\mathbf{p})=|\mathbf{p}|\,Y_{1}^{m}(\hat{\mathbf{p}})\). The partial-wave amplitude between the initial meson and the two final-state mesons is then
\begin{equation}
\mathcal{M}_{LS}(p)=\langle BC;\,LS,\,p\,|\,\hat{\mathcal{T}}\,|\,A\rangle.
\label{eq:amp}
\end{equation}
The amplitude is the overlap of the initial radial function with this operator, so the comparison is made at fixed final states. The partial width is
\begin{equation}
\Gamma=2\pi\frac{E_{B}E_{C}}{M_{A}}\,p\,F\sum_{LS}|\mathcal{M}_{LS}|^{2},
\label{eq:width}
\end{equation}
where \(E_{B}\) and \(E_{C}\) are the final-state energies in the rest frame of the initial state, and \(p\) is the center-of-mass momentum~\cite{Barnes:2005pb,Gui:2018xkw,Duan:2020tsx,Wang:2019mhs}. The flavor factor determined by charge multiplicity is \(F=2\), \(4\), and \(2\) for \(D\bar{D}\), \(D\bar{D}^{*}\), and \(D^{*}\bar{D}^{*}\), and \(F=1\), \(2\), and \(1\) for \(D_{s}\bar{D}_{s}\), \(D_{s}\bar{D}_{s}^{*}\), and \(D_{s}^{*}\bar{D}_{s}^{*}\). The quark masses in the amplitude are \(m_{c}=1.805~\mathrm{GeV}\), \(m_{n}=0.456~\mathrm{GeV}\), and \(m_{s}=0.617~\mathrm{GeV}\)~\cite{Zhang:2026yif}. The masses of final states are from the Gaussian expansion. For each initial function, \(\gamma\) is fixed by the decay \(\psi(3770)\to D\bar{D}\). The width used for that decay is \(27.2~\mathrm{MeV}\)~\cite{ParticleDataGroup:2024cfk}, the PDG total width of \(\psi(3770)\). The \(D\bar{D}\) fraction of this width is \(\left(93^{+8}_{-9}\right)\%\), and the partial width is taken equal to the total width. The calculations then differ only in the initial radial function and in that value of \(\gamma\).

Four initial radial functions enter the partial wave amplitude. Two are numerical eigenfunctions of the Hamiltonian.
One is a Gaussian expansion~\cite{Hiyama:2003cu,Hiyama:2012sma}, for which the basis function reads
\begin{equation}
\phi_{n\ell}(\mathbf{r})=N_{n\ell}\,r^{\ell}\,e^{-\nu_{n} r^{2}}Y_{\ell m}(\hat{\mathbf{r}}),
\label{eq:gem}
\end{equation}
with a geometric progression
\begin{equation}
\nu_{n}=r_{n}^{-2},\qquad
r_{n}=r_{\min}\,a^{n-1},\qquad
a=\Bigl(\frac{r_{\max}}{r_{\min}}\Bigr)^{1/(N_{\max}-1)}.
\label{eq:geom}
\end{equation}
The spectrum referred to here is computed with \(N_{\max}=20\), \(r_{\min}=0.1~\mathrm{fm}\), and \(r_{\max}=30~\mathrm{fm}\)~\cite{Zhang:2026yif}. Because the Gaussian basis functions are not orthogonal, the numerical radial function is the coherent sum weighted by the overlap-normalized eigenvector,
\begin{equation}
\psi_{\mathrm{G}}=\sum_{n=1}^{20} c_{n}^{\mathrm{G}}\,\phi_{n\ell}.
\label{eq:psig}
\end{equation}
The other is the harmonic-oscillator expansion obtained with the same Hamiltonian. Its radial basis is
\begin{equation}
R_{nL}(r)=\mathcal{N}_{nL}\,\beta^{3/2}\,(\beta r)^{L}
L_{n}^{(L+1/2)}(\beta^{2}r^{2})\,e^{-\beta^{2}r^{2}/2},
\label{eq:sho}
\end{equation}
where the scale \(\beta\) is given in GeV and is shared by every function in the basis. The index \(n=0,1,2,\ldots\) counts the Laguerre nodes, with \(n=0\) the ground state of a given \(L\). A nodeless Gaussian of Eq.~\eqref{eq:gem} then coincides with Eq.~\eqref{eq:sho} at \(n=0\) and \(\beta=\sqrt{2\nu}\). This basis is used to reproduce the charmonium spectrum referred to above. The expansion used in the amplitude is
\begin{equation}
\psi_{\mathrm{H}}=\sum_{n=0}^{N_{\max}-1} c_{n}^{\mathrm{H}}\,R_{nL}(r;\beta)\,Y_{LM}(\hat{\mathbf{r}}),
\label{eq:psih}
\end{equation}
with \(\beta=0.30~\mathrm{GeV}\) and \(N_{\max}=32\), fixed by spectrum calculations.

The single effective harmonic-oscillator function retains one term of Eq.~\eqref{eq:sho}. Two scales are fixed from the root-mean-square radius of the Gaussian expansion of the same state. One is
\begin{equation}
\beta_{R}=\frac{\hbar c}{R_{\mathrm{rms}}(\psi_{\mathrm{G}})},
\label{eq:beta}
\end{equation}
where \(R_{\mathrm{rms}}\) is in fm and \(\beta_{R}\) is in GeV. The Laguerre index is \(n-1\) for spectroscopic level \(n\). This scale is the inverse numerical radius, as defined in Ref.~\cite{Luo:2023sra}, so it does not bring the root-mean-square radius of the Laguerre function to \(R_{\mathrm{rms}}(\psi_{\mathrm{G}})\). The other is
\begin{equation}
\beta_{\mathrm{rms}}=\frac{\hbar c}{R_{\mathrm{rms}}}\sqrt{2n+L-\tfrac{1}{2}},
\label{eq:betarms}
\end{equation}
where \(n\) is the spectroscopic level and \(L\) is the orbital angular momentum~\cite{Godfrey:2015dia}. This scale matches the root-mean-square radius of the Laguerre function to that of \(\psi_{\mathrm{G}}\). A single scale \(\beta=0.5~\mathrm{GeV}\) for every state is fixed by the overlap with the potential-model wave function in Ref.~\cite{Barnes:2005pb}. The two single harmonic-oscillator functions are then
\begin{align}
\psi_{\mathrm{S}}(\beta_{R})&=R_{n-1,\,L}\bigl(r;\beta_{R}\bigr)\,Y_{LM}(\hat{\mathbf{r}}),
\label{eq:psis}\\
\psi_{\mathrm{S}}(\beta_{\mathrm{rms}})&=R_{n-1,\,L}\bigl(r;\beta_{\mathrm{rms}}\bigr)\,Y_{LM}(\hat{\mathbf{r}}),
\label{eq:psisrms}
\end{align}
where \(n\) is the spectroscopic level. Each final state \(D\), \(D^{*}\), \(D_s\), and \(D_s^{*}\) is a nodeless function of the form in Eq.~\eqref{eq:psis}, with \(\beta_{R}\) from its own Gaussian radius, so that the comparison isolates the initial radial function.

\section{Masses and radii of the harmonic-oscillator expansion}
\label{sec:scan}

This section determines the numerical radial function \(\psi_{\mathrm{H}}\) by reproducing the charmonium spectrum obtained with the Gaussian expansion in Ref.~\cite{Zhang:2026yif}. The Hamiltonian is diagonalized at \(\beta=0.30\), \(0.50\), and \(0.80~\mathrm{GeV}\), with \(N_{\max}=32\). Bases with larger \(N_{\max}\) are not used, because the lowest eigenvalue collapses and the numerical calculation is no longer variational. A level is regarded as reproduced when its mass and root-mean-square radius still agree with those of \(\psi_{\mathrm{G}}\). 

\begin{figure*}[t]
\includegraphics[width=0.98\textwidth]{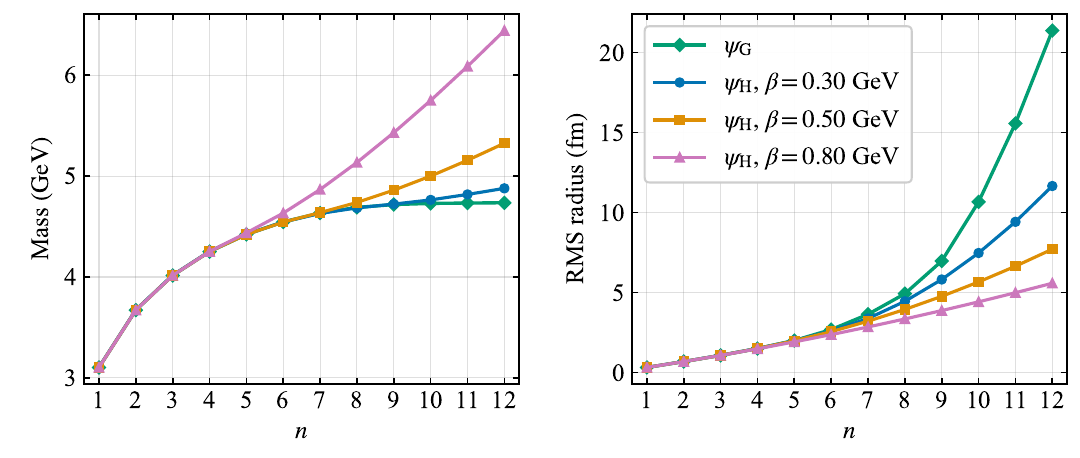}
\caption{Vector charmonium for the screened Godfrey--Isgur Hamiltonian. Diamonds denote the results of $\psi_{\mathrm{G}}$~\cite{Zhang:2026yif}. The remaining curves are $\psi_{\mathrm{H}}$ at $N_{\max}=32$, for the values of $\beta$ shown in the legend.}
\label{fig:sho-beta}
\end{figure*}

Figure~\ref{fig:sho-beta} shows the \(^3S_1\) states trajectory. The masses of $\psi_{\mathrm{G}}$ flatten near \(4.74~\mathrm{GeV}\), while the radius continues to grow rapidly. This mass--radius decoupling is due to the saturation of the screened potential, which at long distance accounts for the unquenching of the higher radial excitations~\cite{Zhang:2026yif,Bai:2026atm}. The Gaussian expansion reaches the mass plateau of the screened potential because it samples the potential with the geometric progression of Eq.~\eqref{eq:geom}. The harmonic-oscillator expansion barely reaches it, as a single value of \(\beta\) is shared by every function in the basis. Each \(\psi_{\mathrm{H}}\) solution follows \(\psi_{\mathrm{G}}\) through the first several levels. Beyond that point the mass keeps rising and the radius grows more slowly, and how far the two solutions agree is set by \(\beta\). 

\begin{table*}[t]
\caption{Vector ($^3S_1$) masses (in MeV) and root-mean-square radii (in fm) at $N_{\max}=32$. $\Delta M$ is the $\psi_{\mathrm{H}}$ mass minus the $\psi_{\mathrm{G}}$ mass.}
\label{tab:3s1}
\begin{ruledtabular}
\begin{tabular}{crrrrrrrr}
$n$ & \multicolumn{2}{c}{$\psi_{\mathrm{G}}$} & \multicolumn{2}{c}{$\psi_{\mathrm{H}}$, $\beta=0.30~\mathrm{GeV}$} & \multicolumn{2}{c}{$\psi_{\mathrm{H}}$, $\beta=0.50~\mathrm{GeV}$} & \multicolumn{2}{c}{$\psi_{\mathrm{H}}$, $\beta=0.80~\mathrm{GeV}$} \\
\cline{2-3}\cline{4-5}\cline{6-7}\cline{8-9}
 & $M$ & $R_{\mathrm{rms}}$ & $\Delta M$ & $R_{\mathrm{rms}}$ & $\Delta M$ & $R_{\mathrm{rms}}$ & $\Delta M$ & $R_{\mathrm{rms}}$ \\
\hline
1  & 3103.4 &  0.320 &  $+2.8$ & 0.323 &  $+0.1$ & 0.320 &   $+0.0$ & 0.320 \\
2  & 3671.8 &  0.687 &  $+3.2$ & 0.692 &  $+0.1$ & 0.687 &   $+0.0$ & 0.687 \\
3  & 4015.4 &  1.074 &  $+3.2$ & 1.081 &  $+0.1$ & 1.074 &   $+0.0$ & 1.074 \\
4  & 4251.8 &  1.498 &  $+3.0$ & 1.508 &  $+0.1$ & 1.498 &   $+0.7$ & 1.483 \\
5  & 4421.9 &  2.001 &  $+2.2$ & 1.999 &  $-0.3$ & 1.986 &  $+15.6$ & 1.916 \\
6  & 4546.0 &  2.686 &  $-0.4$ & 2.599 &  $-2.1$ & 2.557 &  $+87.3$ & 2.371 \\
7  & 4634.3 &  3.642 &  $-4.1$ & 3.380 &  $+4.3$ & 3.210 & $+233.1$ & 2.849 \\
8  & 4689.8 &  4.927 &  $-4.7$ & 4.452 & $+49.3$ & 3.945 & $+445.8$ & 3.350 \\
9  & 4718.3 &  6.972 &  $+4.6$ & 5.816 & $+142.6$ & 4.763 & $+713.1$ & 3.874 \\
10 & 4729.4 & 10.665 & $+35.1$ & 7.472 & $+271.3$ & 5.663 & $+1020.7$ & 4.420 \\
\end{tabular}
\end{ruledtabular}
\end{table*}

Table~\ref{tab:3s1} lists the \(^3S_1\) masses and radii at $N_{\max}=32$. As $\beta$ is raised up to the ground-state scale, fewer levels still agree in mass and radius. At $\beta=0.80~\mathrm{GeV}$, the scale suggested by the \(^3S_1\) ground state, the two functions agree through $n=4$ and separate at $n=5$. At $\beta=0.50~\mathrm{GeV}$ the radius has left $\psi_{\mathrm{G}}$ at $n=7$, while the mass shift is still only $4.3~\mathrm{MeV}$. At $\beta=0.30~\mathrm{GeV}$ the mass and radius agree through $n=8$, and $\psi_{\mathrm{H}}$ follows the $\psi_{\mathrm{G}}$ mass gaps through that level. At $n=9$ the mass shift is still $4.6~\mathrm{MeV}$, but the radius has left $\psi_{\mathrm{G}}$. Beyond $n=8$ the $\psi_{\mathrm{H}}$ mass gaps increase again, and the eigenvalues continue upward through $4.74~\mathrm{GeV}$. At this $\beta$ the nodeless basis function already has $R_{\mathrm{rms}}=0.81~\mathrm{fm}$, so the short-distance behavior is carried by the higher functions. The comparison supports $\psi_{\mathrm{H}}$ at $\beta=0.30~\mathrm{GeV}$ and $N_{\max}=32$ through the $8S$ level. This radial function is used to compute the partial widths, and the $9S$ level is omitted.

\section{Open-flavor partial widths}
\label{sec:widths}

The four initial radial functions are compared in the six ground channels of Eq.~\eqref{eq:width}. The aim of this study is to reveal the radial node effects on the $^3P_0$ decay, not to assign the states or to compute a complete width. The open $S{+}P$ channels and the coupled-channel calculations are therefore omitted. Table~\ref{tab:wgem} gives the partial widths of $\psi_{\mathrm{G}}$, Table~\ref{tab:wh} those of $\psi_{\mathrm{H}}$, and Table~\ref{tab:wcmp} those of $\psi_{\mathrm{S}}(\beta_{R})$ and $\psi_{\mathrm{S}}(\beta_{\mathrm{rms}})$. The values of $\gamma$ are $0.261$ for $\psi_{\mathrm{G}}$, $0.260$ for $\psi_{\mathrm{H}}$, $0.267$ for $\psi_{\mathrm{S}}(\beta_{R})$, and $0.265$ for $\psi_{\mathrm{S}}(\beta_{\mathrm{rms}})$. \(\Gamma_{\rm th}\) sums the six ground channels and is not a total width matched to the experimental value \(\Gamma_{\rm exp}\). The phase space is evaluated with the $\psi_{\mathrm{G}}$ masses, so the same $M_{\rm th}$ underlies the three tables. Owning to the same final-state wave functions of Eq.~(\ref{eq:psis}), the four calculations only differ in the values of \(\gamma\) and the initial radial functions.

\begin{table*}[!htbp]
\caption{Partial widths, in MeV, with $\psi_{\mathrm{G}}$ as the initial state. An entry $\cdots$ marks a channel that is closed or forbidden, and an entry $0.0$ marks an open channel below $0.05\,\mathrm{MeV}$. $\Gamma_{\rm th}$ sums the six ground channels at $\gamma=0.261$, fixed so that the calculated $\psi(3770)\to D\bar{D}$ width equals the PDG total width $27.2\,\mathrm{MeV}$.}
\label{tab:wgem}
\begin{tabular*}{\textwidth}{@{\extracolsep{\fill}}llrrrrrrrrr}
\toprule[1.0pt]
\toprule[1.0pt]
Level & State & $M_{\rm th}$ & $D\bar{D}$ & $D\bar{D}^{*}$ & $D^{*}\bar{D}^{*}$ & $D_{s}\bar{D}_{s}$ & $D_{s}\bar{D}_{s}^{*}$ & $D_{s}^{*}\bar{D}_{s}^{*}$ & $\Gamma_{\rm th}$ & $\Gamma_{\rm exp}$ \\
\midrule[0.75pt]
$1^{3}D_{1}$ & $\psi(3770)$ & 3787 & 27.2 & $\cdots$ & $\cdots$ & $\cdots$ & $\cdots$ & $\cdots$ & 27.2 & $27.2\pm 1.0$ \\
$1^{3}D_{3}$ & $\psi_{3}(3842)$ & 3843 & 0.8 & $\cdots$ & $\cdots$ & $\cdots$ & $\cdots$ & $\cdots$ & 0.8 & $2.8\pm 0.6$ \\
$2^{3}P_{0}$ &  & 3851 & 101.4 & $\cdots$ & $\cdots$ & $\cdots$ & $\cdots$ & $\cdots$ & 101.4 &  \\
$2^{3}P_{2}$ & $\chi_{c2}(3930)$ & 3935 & 18.0 & 10.6 & $\cdots$ & $\cdots$ & $\cdots$ & $\cdots$ & 28.6 & $35.2\pm 2.2$ \\
$3^{1}S_{0}$ &  & 3989 & $\cdots$ & 88.4 & $\cdots$ & $\cdots$ & $\cdots$ & $\cdots$ & 88.4 &  \\
$3^{3}S_{1}$ & $\psi(4040)$ & 4015 & 0.1 & 38.0 & 1.5 & 1.5 & $\cdots$ & $\cdots$ & 41.0 & $84\pm 12$ \\
$4^{3}S_{1}$ & $\psi(4230)$ & 4252 & 0.1 & 5.3 & 20.8 & 0.4 & 2.5 & 0.0 & 29.0 & $51\pm 7$ \\
$5^{3}S_{1}$ & $\psi(4415)$ & 4422 & 0.1 & 1.7 & 9.5 & 0.1 & 1.3 & 0.5 & 13.1 & $110\pm 22$ \\
$6^{3}S_{1}$ &  & 4546 & 0.1 & 0.7 & 4.6 & 0.1 & 0.6 & 0.5 & 6.5 &  \\
$7^{3}S_{1}$ &  & 4634 & 0.0 & 0.4 & 2.6 & 0.0 & 0.4 & 0.4 & 3.7 &  \\
$8^{3}S_{1}$ &  & 4690 & 0.0 & 0.2 & 1.7 & 0.0 & 0.2 & 0.3 & 2.5 &  \\
\bottomrule[1.0pt]
\bottomrule[1.0pt]
\end{tabular*}
\end{table*}

\begin{table*}[!htbp]
\caption{Partial widths, in MeV, with $\psi_{\mathrm{H}}$ as the initial state at $\beta=0.30~\mathrm{GeV}$ and $N_{\max}=32$. An entry $\cdots$ marks a channel that is closed or forbidden, and an entry $0.0$ marks an open channel below $0.05\,\mathrm{MeV}$. $\Gamma_{\rm th}$ sums the six ground channels at $\gamma=0.260$.}
\label{tab:wh}
\begin{tabular*}{\textwidth}{@{\extracolsep{\fill}}llrrrrrrrrr}
\toprule[1.0pt]
\toprule[1.0pt]
Level & State & $M_{\rm th}$ & $D\bar{D}$ & $D\bar{D}^{*}$ & $D^{*}\bar{D}^{*}$ & $D_{s}\bar{D}_{s}$ & $D_{s}\bar{D}_{s}^{*}$ & $D_{s}^{*}\bar{D}_{s}^{*}$ & $\Gamma_{\rm th}$ & $\Gamma_{\rm exp}$ \\
\midrule[0.75pt]
$1^{3}D_{1}$ & $\psi(3770)$ & 3787 & 27.2 & $\cdots$ & $\cdots$ & $\cdots$ & $\cdots$ & $\cdots$ & 27.2 & $27.2\pm 1.0$ \\
$1^{3}D_{3}$ & $\psi_{3}(3842)$ & 3843 & 0.8 & $\cdots$ & $\cdots$ & $\cdots$ & $\cdots$ & $\cdots$ & 0.8 & $2.8\pm 0.6$ \\
$2^{3}P_{0}$ &  & 3851 & 94.5 & $\cdots$ & $\cdots$ & $\cdots$ & $\cdots$ & $\cdots$ & 94.5 &  \\
$2^{3}P_{2}$ & $\chi_{c2}(3930)$ & 3935 & 17.9 & 10.6 & $\cdots$ & $\cdots$ & $\cdots$ & $\cdots$ & 28.5 & $35.2\pm 2.2$ \\
$3^{1}S_{0}$ &  & 3989 & $\cdots$ & 80.2 & $\cdots$ & $\cdots$ & $\cdots$ & $\cdots$ & 80.2 &  \\
$3^{3}S_{1}$ & $\psi(4040)$ & 4015 & 0.0 & 36.2 & 1.4 & 1.4 & $\cdots$ & $\cdots$ & 39.1 & $84\pm 12$ \\
$4^{3}S_{1}$ & $\psi(4230)$ & 4252 & 0.1 & 4.7 & 20.4 & 0.4 & 2.4 & 0.0 & 28.0 & $51\pm 7$ \\
$5^{3}S_{1}$ & $\psi(4415)$ & 4422 & 0.1 & 1.4 & 9.3 & 0.1 & 1.2 & 0.5 & 12.6 & $110\pm 22$ \\
$6^{3}S_{1}$ &  & 4546 & 0.1 & 0.5 & 4.7 & 0.0 & 0.6 & 0.6 & 6.5 &  \\
$7^{3}S_{1}$ &  & 4634 & 0.1 & 0.2 & 2.5 & 0.0 & 0.3 & 0.4 & 3.5 &  \\
$8^{3}S_{1}$ &  & 4690 & 0.0 & 0.1 & 1.3 & 0.0 & 0.2 & 0.2 & 1.9 &  \\
\bottomrule[1.0pt]
\bottomrule[1.0pt]
\end{tabular*}
\end{table*}

\begin{table*}[!htbp]
\caption{Partial widths, in MeV, for $\psi_{\mathrm{S}}(\beta_{R})$ and $\psi_{\mathrm{S}}(\beta_{\mathrm{rms}})$. An entry $\cdots$ marks a closed or forbidden channel, and $0.0$ marks an open channel below $0.05\,\mathrm{MeV}$. $\Gamma_{\rm th}$ sums the six ground channels. The values of $\gamma$ are determined to be $0.267$ and $0.265$.}
\label{tab:wcmp}
\begin{tabular*}{\textwidth}{@{\extracolsep{\fill}}lrrrrrrrrrrrrrr}
\toprule[1.0pt]
\toprule[1.0pt]
& \multicolumn{7}{c}{$\psi_{\mathrm{S}}(\beta_{R})$} & \multicolumn{7}{c}{$\psi_{\mathrm{S}}(\beta_{\mathrm{rms}})$} \\
\cline{2-8}\cline{9-15}
Level & $D\bar{D}$ & $D\bar{D}^{*}$ & $D^{*}\bar{D}^{*}$ & $D_{s}\bar{D}_{s}$ & $D_{s}\bar{D}_{s}^{*}$ & $D_{s}^{*}\bar{D}_{s}^{*}$ & $\Gamma_{\rm th}$ & $D\bar{D}$ & $D\bar{D}^{*}$ & $D^{*}\bar{D}^{*}$ & $D_{s}\bar{D}_{s}$ & $D_{s}\bar{D}_{s}^{*}$ & $D_{s}^{*}\bar{D}_{s}^{*}$ & $\Gamma_{\rm th}$ \\
\midrule[0.75pt]
$1^{3}D_{1}$ & 27.2 & $\cdots$ & $\cdots$ & $\cdots$ & $\cdots$ & $\cdots$ & 27.2 & 27.2 & $\cdots$ & $\cdots$ & $\cdots$ & $\cdots$ & $\cdots$ & 27.2 \\
$1^{3}D_{3}$ & 1.1 & $\cdots$ & $\cdots$ & $\cdots$ & $\cdots$ & $\cdots$ & 1.1 & 0.8 & $\cdots$ & $\cdots$ & $\cdots$ & $\cdots$ & $\cdots$ & 0.8 \\
$2^{3}P_{0}$ & 105.6 & $\cdots$ & $\cdots$ & $\cdots$ & $\cdots$ & $\cdots$ & 105.6 & 8.7 & $\cdots$ & $\cdots$ & $\cdots$ & $\cdots$ & $\cdots$ & 8.7 \\
$2^{3}P_{2}$ & 13.4 & 4.2 & $\cdots$ & $\cdots$ & $\cdots$ & $\cdots$ & 17.5 & 7.3 & 6.4 & $\cdots$ & $\cdots$ & $\cdots$ & $\cdots$ & 13.7 \\
$3^{1}S_{0}$ & $\cdots$ & 21.8 & $\cdots$ & $\cdots$ & $\cdots$ & $\cdots$ & 21.8 & $\cdots$ & 9.3 & $\cdots$ & $\cdots$ & $\cdots$ & $\cdots$ & 9.3 \\
$3^{3}S_{1}$ & 21.8 & 28.6 & 0.0 & 2.2 & $\cdots$ & $\cdots$ & 52.6 & 2.3 & 1.3 & 0.5 & 0.0 & $\cdots$ & $\cdots$ & 4.0 \\
$4^{3}S_{1}$ & 17.9 & 84.0 & 142.0 & 12.8 & 34.9 & 8.2 & 299.7 & 1.7 & 5.6 & 0.5 & 0.5 & 0.3 & 0.0 & 8.5 \\
$5^{3}S_{1}$ & 5.4 & 30.5 & 86.2 & 8.1 & 38.9 & 71.1 & 240.4 & 0.0 & 2.6 & 7.6 & 0.2 & 1.4 & 0.8 & 12.7 \\
$6^{3}S_{1}$ & 1.2 & 6.6 & 20.7 & 3.1 & 17.1 & 45.1 & 93.7 & 5.1 & 4.8 & 0.0 & 0.4 & 0.0 & 1.7 & 12.1 \\
$7^{3}S_{1}$ & 0.2 & 1.2 & 3.8 & 1.0 & 5.5 & 16.3 & 28.0 & 14.7 & 43.5 & 40.4 & 4.7 & 7.8 & 1.8 & 112.7 \\
$8^{3}S_{1}$ & 0.1 & 0.3 & 0.8 & 0.3 & 1.8 & 5.3 & 8.5 & 13.6 & 57.0 & 99.0 & 8.5 & 26.7 & 27.7 & 232.4 \\
\bottomrule[1.0pt]
\bottomrule[1.0pt]
\end{tabular*}
\end{table*}

The partial widths of $\psi_{\mathrm{G}}$ and $\psi_{\mathrm{H}}$ agree channel by channel through the $8S$ level. On the vector ground channels the difference on any one channel is at most $2~\mathrm{MeV}$. At $3^{3}S_{1}$ the $D\bar{D}$ partial width is $21.8~\mathrm{MeV}$ for $\psi_{\mathrm{S}}(\beta_{R})$ and $0.1~\mathrm{MeV}$ for $\psi_{\mathrm{G}}$, while $D\bar{D}^{*}$ remains comparable, $28.6~\mathrm{MeV}$ against $38.0~\mathrm{MeV}$. The six-channel sums for $\psi_{\mathrm{S}}(\beta_{R})$ stay within about $30\%$, $52.6~\mathrm{MeV}$ against $41.0~\mathrm{MeV}$. For $\psi_{\mathrm{S}}(\beta_{\mathrm{rms}})$ the sum at the same level is $4.0~\mathrm{MeV}$. Its $D\bar{D}$ width is $2.3~\mathrm{MeV}$ against $0.1~\mathrm{MeV}$, and its $D\bar{D}^{*}$ width is $1.3~\mathrm{MeV}$ against $38.0~\mathrm{MeV}$. At $4S$ the $\beta_{R}$ sum reaches $299.7~\mathrm{MeV}$, against $29.0~\mathrm{MeV}$. $D\bar{D}^{*}$ is $84.0~\mathrm{MeV}$ against $5.3~\mathrm{MeV}$, and $D^{*}\bar{D}^{*}$ is $142.0~\mathrm{MeV}$ against $20.8~\mathrm{MeV}$. The $\beta_{\mathrm{rms}}$ sum is $8.5~\mathrm{MeV}$. The $D\bar{D}^{*}$ width stays close to that of $\psi_{\mathrm{G}}$, $5.6~\mathrm{MeV}$ against $5.3~\mathrm{MeV}$, while $D^{*}\bar{D}^{*}$ is $0.5~\mathrm{MeV}$ against $20.8~\mathrm{MeV}$. The $\beta_{R}$ sum then decreases through $5S$ and $6S$, where the sums are $240.4$ and $93.7~\mathrm{MeV}$ against $13.1$ and $6.5~\mathrm{MeV}$. At $5S$, $D\bar{D}^{*}$, $D^{*}\bar{D}^{*}$, and $D_{s}^{*}\bar{D}_{s}^{*}$ are $30.5$, $86.2$, and $71.1~\mathrm{MeV}$ against $1.7$, $9.5$, and $0.5~\mathrm{MeV}$. At $6S$ the largest value is $D_{s}^{*}\bar{D}_{s}^{*}$, $45.1~\mathrm{MeV}$ against $0.5~\mathrm{MeV}$, and $D^{*}\bar{D}^{*}$ is $20.7~\mathrm{MeV}$ against $4.6~\mathrm{MeV}$. The $\beta_{\mathrm{rms}}$ sums on these two levels are $12.7~\mathrm{MeV}$ against $13.1~\mathrm{MeV}$ at $5S$, and $12.1~\mathrm{MeV}$ against $6.5~\mathrm{MeV}$ at $6S$. At $6S$, $D\bar{D}$ is $5.1~\mathrm{MeV}$ against $0.1~\mathrm{MeV}$, and $D^{*}\bar{D}^{*}$ lies below $0.05~\mathrm{MeV}$ against $4.6~\mathrm{MeV}$. At $7S$ and $8S$ the $\beta_{R}$ sums fall to $28.0$ and $8.5~\mathrm{MeV}$, against $3.7$ and $2.5~\mathrm{MeV}$, while the $\beta_{\mathrm{rms}}$ sums rise to $112.7$ and $232.4~\mathrm{MeV}$. At $8S$ the $\beta_{\mathrm{rms}}$ widths on $D\bar{D}^{*}$ and $D^{*}\bar{D}^{*}$ are $57.0~\mathrm{MeV}$ and $99.0~\mathrm{MeV}$, against $0.2~\mathrm{MeV}$ and $1.7~\mathrm{MeV}$.

The four calculations differ in the partial widths. Through the $8S$ level the partial widths of $\psi_{\mathrm{H}}$ agree with those of $\psi_{\mathrm{G}}$. However, those of $\psi_{\mathrm{S}}(\beta_{R})$ and $\psi_{\mathrm{S}}(\beta_{\mathrm{rms}})$ do not, and the difference changes with the radial level and with the channel. Every partial width scales as $\gamma^{2}$. The four values of $\gamma$ differ only in the third digit, from $0.260$ to $0.267$, so the differences primarily come from the initial radial functions. The corresponding node effects are discussed in the next section, Sec.~\ref{sec:nodes}.

\section{Radial node effects on the amplitude}
\label{sec:nodes}

\begin{figure*}[t]
\includegraphics[width=0.98\textwidth]{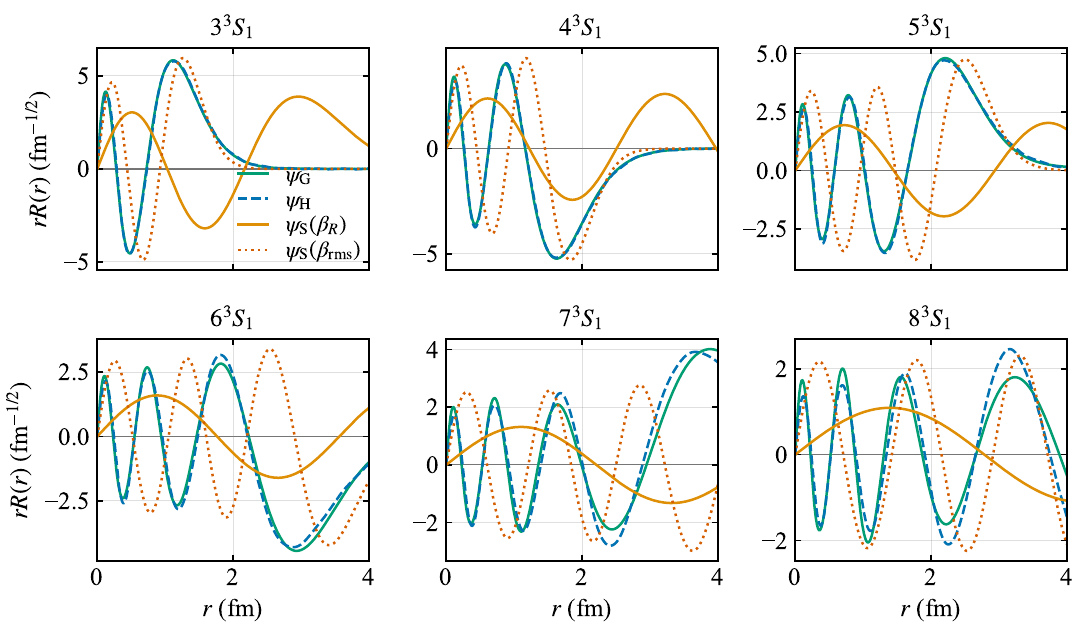}
\caption{Radial functions of $n^{3}S_{1}$ for $n=3$ through $n=8$, plotted as $rR(r)$ on $0$--$4~\mathrm{fm}$ and phased so that $R(r)$ is positive at the origin. The green curve is $\psi_{\mathrm{G}}$, the blue dashed curve is $\psi_{\mathrm{H}}$ at $\beta=0.30~\mathrm{GeV}$ and $N_{\max}=32$, the orange curve is $\psi_{\mathrm{S}}(\beta_{R})$, and the dotted curve is $\psi_{\mathrm{S}}(\beta_{\mathrm{rms}})$.}
\label{fig:radial}
\end{figure*}

The four initial radial functions are shown in Fig.~\ref{fig:radial}, as \(rR(r)\) on \(0\)--\(4~\mathrm{fm}\) for \(n^{3}S_{1}\) from \(3S\) through \(8S\), and Table~\ref{tab:nodes} lists the root-mean-square radius and the radial node positions. \(\psi_{\mathrm{G}}\) and \(\psi_{\mathrm{H}}\) lie together on this interval, and therefore can be regarded as comparable. The first node of \(\psi_{\mathrm{G}}\) stays between \(0.28\) and \(0.22~\mathrm{fm}\), the outermost node moves from \(0.72~\mathrm{fm}\) at \(3S\) to \(3.89~\mathrm{fm}\) at \(8S\), and the radius grows from \(1.07~\mathrm{fm}\) to \(4.93~\mathrm{fm}\). \(\psi_{\mathrm{S}}(\beta_{R})\) has the same number of nodes, but they lie much farther out. At \(3S\) the radius is \(2.52~\mathrm{fm}\) and the first node is at \(1.03~\mathrm{fm}\), and at \(8S\) the radius is \(19.4~\mathrm{fm}\) and the first node is at \(2.78~\mathrm{fm}\). Among the four choices, the behavior of \(\psi_{\mathrm{S}}(\beta_{R})\) is the most different. Equation~\eqref{eq:betarms} then gives \(\psi_{\mathrm{S}}(\beta_{\mathrm{rms}})\) the radius of \(\psi_{\mathrm{G}}\). At \(4^{3}S_{1}\) that radius is \(1.50~\mathrm{fm}\), against \(4.10~\mathrm{fm}\) for \(\psi_{\mathrm{S}}(\beta_{R})\), while the first node lies at \(0.45~\mathrm{fm}\) for \(\beta_{\mathrm{rms}}\), against \(0.26~\mathrm{fm}\) for \(\psi_{\mathrm{G}}\) and \(1.22~\mathrm{fm}\) for \(\beta_{R}\). From \(3S\) to \(8S\), the behavior of \(\psi_{\mathrm{S}}(\beta_{\mathrm{rms}})\) is similar to that of \(\psi_{\mathrm{G}}\), but not precise enough.

\begin{table*}[t]
\caption{Root-mean-square radii and nodes of the radial functions shown in Fig.~\ref{fig:radial}. $r^{\mathrm{node}}_{1}$ and $r^{\mathrm{node}}_{2}$ are the first and second nodes, and $r^{\mathrm{node}}_{\mathrm{out}}$ is the outermost node. For $3^{3}S_{1}$ the second node is the outermost node. Nodes beyond $4~\mathrm{fm}$ are not shown in that figure.}
\label{tab:nodes}
\begin{ruledtabular}
\begin{tabular}{crrrrrrrrrrrr}
 & \multicolumn{3}{c}{$R_{\mathrm{rms}}\,(\mathrm{fm})$} & \multicolumn{3}{c}{$r^{\mathrm{node}}_{1}\,(\mathrm{fm})$} & \multicolumn{3}{c}{$r^{\mathrm{node}}_{2}\,(\mathrm{fm})$} & \multicolumn{3}{c}{$r^{\mathrm{node}}_{\mathrm{out}}\,(\mathrm{fm})$} \\
\cline{2-4}\cline{5-7}\cline{8-10}\cline{11-13}
State & $\psi_{\mathrm{G}}$ & $\beta_{R}$ & $\beta_{\mathrm{rms}}$ & $\psi_{\mathrm{G}}$ & $\beta_{R}$ & $\beta_{\mathrm{rms}}$ & $\psi_{\mathrm{G}}$ & $\beta_{R}$ & $\beta_{\mathrm{rms}}$ & $\psi_{\mathrm{G}}$ & $\beta_{R}$ & $\beta_{\mathrm{rms}}$ \\
\hline
$3^{3}S_{1}$ & $1.07$ & $2.52$ & $1.07$ & $0.28$ & $1.03$ & $0.44$ & $0.72$ & $2.17$ & $0.92$ & $0.72$ & $2.17$ & $0.92$ \\
$4^{3}S_{1}$ & $1.50$ & $4.10$ & $1.50$ & $0.26$ & $1.22$ & $0.45$ & $0.62$ & $2.51$ & $0.92$ & $1.16$ & $3.97$ & $1.45$ \\
$5^{3}S_{1}$ & $2.00$ & $6.17$ & $2.00$ & $0.24$ & $1.45$ & $0.47$ & $0.58$ & $2.94$ & $0.95$ & $1.65$ & $6.39$ & $2.07$ \\
$6^{3}S_{1}$ & $2.68$ & $9.11$ & $2.69$ & $0.23$ & $1.76$ & $0.52$ & $0.55$ & $3.56$ & $1.05$ & $2.23$ & $9.85$ & $2.90$ \\
$7^{3}S_{1}$ & $3.62$ & $13.4$ & $3.64$ & $0.23$ & $2.21$ & $0.60$ & $0.53$ & $4.44$ & $1.21$ & $2.95$ & $14.9$ & $4.07$ \\
$8^{3}S_{1}$ & $4.93$ & $19.4$ & $4.93$ & $0.22$ & $2.78$ & $0.71$ & $0.52$ & $5.60$ & $1.42$ & $3.89$ & $22.2$ & $5.63$ \\
\end{tabular}
\end{ruledtabular}
\end{table*}

The partial widths in Sec.~\ref{sec:widths} differ where these functions differ, so the amplitude is derived here to determine how the radial function enters. The amplitude is obtained from the matrix element in Eq.~\eqref{eq:t3p0}, written as in Eq.~\eqref{eq:amp}. The spin, flavor, color, and angular-momentum recoupling does not depend on the radial functions. For one partial wave it leaves a coefficient \(\mathcal{C}_{LS}\) and one overlap,
\begin{equation}
\mathcal{M}_{LS}(P)=\gamma\,\mathcal{C}_{LS}\,I(P).
\label{eq:mls}
\end{equation}
The overlap reads
\begin{equation}
\begin{split}
I(P)=\int d^{3}\mathbf{p}\;&
\psi_{B}^{*}\Bigl(\mathbf{p}-\frac{m_{1}}{m_{1}+m_{3}}\mathbf{P}\Bigr)
\psi_{C}^{*}\Bigl(\mathbf{p}-\frac{m_{2}}{m_{2}+m_{3}}\mathbf{P}\Bigr)\\
&\times\mathcal{Y}_{1}^{m}(\mathbf{p}-\mathbf{P})\,
\psi_{A}(\mathbf{p}).
\end{split}
\label{eq:overlap}
\end{equation}
The final state \(B\) carries momentum \(\mathbf{P}\) in the rest frame of the initial state. The masses \(m_{1}\) and \(m_{2}\) are the quarks masses in the initial meson, and \(m_{3}\) is the mass of the created quark. The arguments of \(\psi_{B}\) and \(\psi_{C}\) are the relative momenta in the two final mesons, and the one of \(\mathcal{Y}_{1}^{m}\) is the relative momentum of the created pair, as in the quark-pair-creation overlap of Ref.~\cite{Duan:2020tsx}. The final states are held fixed, so only \(\psi_{A}\) changes from one curve to the next. With \(\psi_{A}(\mathbf{p})=R(p)\,Y_{L_{A}M}(\hat{\mathbf{p}})\), the partial-wave projection of Eq.~\eqref{eq:overlap} becomes
\begin{equation}
I_{LS}(P)=\int_{0}^{\infty}f_{LS}(p;P)\,R(p)\,p^{2}\,dp.
\label{eq:fls}
\end{equation}
The scalar \(f_{LS}(p;P)\) collects the angular integral over the final-state wave functions and \(\mathcal{Y}_{1}^{m}(\mathbf{p}-\mathbf{P})\). Define the kernels
\begingroup
\interdisplaylinepenalty=10000
\begin{align}
K_{LS}(p)&=\gamma\,\mathcal{C}_{LS}\,f_{LS}(p;P),
\label{eq:kp}\\
K_{LS}(r)&=(-i)^{L_{A}}\sqrt{\frac{2}{\pi}}
\int_{0}^{\infty}j_{L_{A}}(pr)\,K_{LS}(p)\,p^{2}\,dp,
\label{eq:kform}
\end{align}
\endgroup
which are Fourier-Bessel transforms of one another. The radial function is transformed in the same way,
\begin{equation}
R(p)=(-i)^{L_{A}}\sqrt{\frac{2}{\pi}}
\int_{0}^{\infty}j_{L_{A}}(pr)\,R(r)\,r^{2}\,dr.
\label{eq:bessel}
\end{equation}
Substitution of Eq.~\eqref{eq:bessel} into Eqs.~\eqref{eq:mls} and \eqref{eq:fls}, followed by an interchange of the integrals, gives the two equivalent forms
\begin{equation}
\begin{aligned}
\mathcal{M}_{LS}
&=\int_{0}^{\infty}K_{LS}(p)\,R(p)\,p^{2}\,dp\\
&=\int_{0}^{\infty}K_{LS}(r)\,R(r)\,r^{2}\,dr.
\end{aligned}
\label{eq:mfull}
\end{equation}
Here, \(K_{LS}\) names the decay kernel, fixed by the final states, the partial wave, and the parameter \(\gamma\). The initial radial function enters only as \(R(r)\) in Eq.~\eqref{eq:mfull}. For \(n^{3}S_{1}\to D\bar{D}^{*}\) the initial orbital angular momentum is zero and the partial wave is \((L,S)=(1,1)\), so the decay kernel holds \(K_{11}(r)\) and \(K_{11}(p)\). The final states are nodeless functions, and \(K_{11}(r)\) is concentrated at small \(r\), so it is straight forward to investigate the node effects in coordinate space.

\begin{figure*}[t]
\centering
\includegraphics[width=0.98\textwidth]{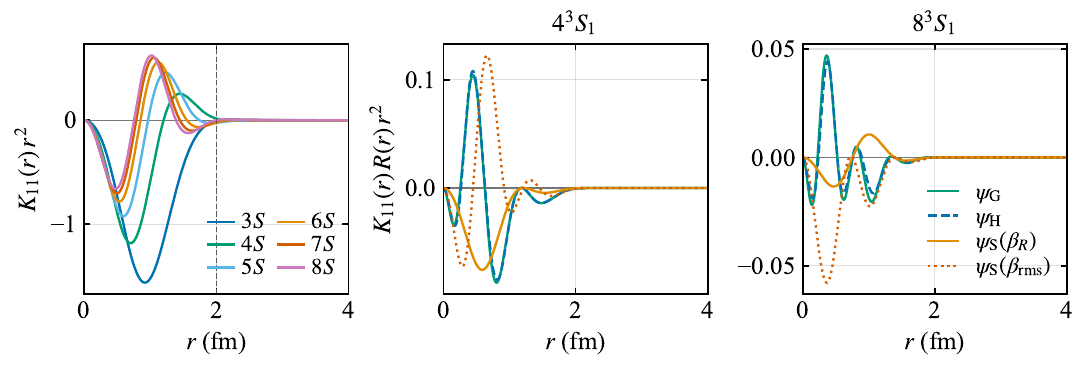}
\caption{Integral weight $K_{11}(r)r^{2}$ of $n^{3}S_{1}\to D\bar{D}^{*}$ for $n=3$ through $n=8$, and the integrand $K_{11}(r)R(r)r^{2}$ at $4^{3}S_{1}$ and $8^{3}S_{1}$. The calculation uses a unified $\gamma=1$. The area under each integrand is the amplitude $\mathcal{M}_{11}$.}
\label{fig:integrand}
\end{figure*}

Figure~\ref{fig:integrand} shows the integral weight \(K_{11}(r)r^{2}\) of \(D\bar{D}^{*}\). This weight has fallen by \(2~\mathrm{fm}\), and it is negative at small \(r\). The first zero point \(r^{\mathrm{zero}}_1\) lies at \(2.05~\mathrm{fm}\) at \(3S\), where the weight has already vanished, so the farther piece beyond it is negligible. The \(r^{\mathrm{zero}}_1\) then moves inward, to \(1.20~\mathrm{fm}\) at \(4S\) and to \(0.75~\mathrm{fm}\) at \(8S\). From \(5S\) a second zero point enters the weight. At \(8S\) the zero points are \(0.75~\mathrm{fm}\) and \(1.39~\mathrm{fm}\), and the weight beyond the second zero has a smaller contribution. Table~\ref{tab:ksupp} gives the support of the kernels \(K_{10}(r)\), \(K_{11}(r)\), and \(K_{12}(r)\) for \(D\bar{D}\), \(D\bar{D}^{*}\), and \(D^{*}\bar{D}^{*}\) from \(3S\) through \(8S\). The two-body threshold \(M_{B}+M_{C}\) fixes the momentum \(P\). A small \(P\) leaves the kernel extended, and the \(r_{98}\) that encloses \(98\%\) of \(|K_{LS}(r)|r^{2}\) is large. At \(3S\), \(D^{*}\bar{D}^{*}\) has \(P=0.07~\mathrm{GeV}\), while the kernel keeps one sign and \(r_{98}=2.19~\mathrm{fm}\). For a larger \(P\) the \(r^{\mathrm{zero}}_1\) moves inward, and \(r_{98}\) lies between about \(1.5~\mathrm{fm}\) and about \(1.9~\mathrm{fm}\). The amplitude is sensitive to the first radial node, due to the behavior of the decay kernel. The node contributes only when it lies inside \(r_{98}\), and the precise position matters as well, because \(r^{\mathrm{zero}}_{1}\) changes with the channels.

\begin{table*}[t]
\caption{Support of the decay kernel for \(n^{3}S_{1}\) into ground-state charmed mesons. \(P\) is the center-of-mass momentum in GeV. \(r_{98}\) is the radius, in fm, that encloses \(98\%\) of \(|K_{LS}(r)|r^{2}\). \(r^{\mathrm{zero}}_{1}\) is the first zero point of \(K_{LS}(r)\), in fm. An entry \(\cdots\) means that the kernel does not change sign inside \(6~\mathrm{fm}\).}
\label{tab:ksupp}
\begin{ruledtabular}
\begin{tabular}{crrrrrrrrr}
$n$ & \multicolumn{3}{c}{$D\bar{D}$} & \multicolumn{3}{c}{$D\bar{D}^{*}$} & \multicolumn{3}{c}{$D^{*}\bar{D}^{*}$} \\
\cline{2-4}\cline{5-7}\cline{8-10}
 & $P$ & $r_{98}$ & $r^{\mathrm{zero}}_{1}$ & $P$ & $r_{98}$ & $r^{\mathrm{zero}}_{1}$ & $P$ & $r_{98}$ & $r^{\mathrm{zero}}_{1}$ \\
\hline
3 & 0.74 & 1.59 & 1.45 & 0.53 & 1.65 & 2.05 & 0.07 & 2.19 & $\cdots$ \\
4 & 1.02 & 1.56 & 1.03 & 0.88 & 1.74 & 1.20 & 0.70 & 1.91 & 1.52 \\
5 & 1.19 & 1.51 & 0.86 & 1.07 & 1.63 & 0.97 & 0.93 & 1.78 & 1.12 \\
6 & 1.30 & 1.64 & 0.78 & 1.19 & 1.78 & 0.85 & 1.07 & 1.90 & 0.95 \\
7 & 1.38 & 1.62 & 0.73 & 1.27 & 1.75 & 0.79 & 1.16 & 1.89 & 0.87 \\
8 & 1.42 & 1.60 & 0.70 & 1.32 & 1.73 & 0.75 & 1.21 & 1.87 & 0.82 \\
\end{tabular}
\end{ruledtabular}
\end{table*}

\begin{figure*}[t]
\centering
\includegraphics[width=0.98\textwidth]{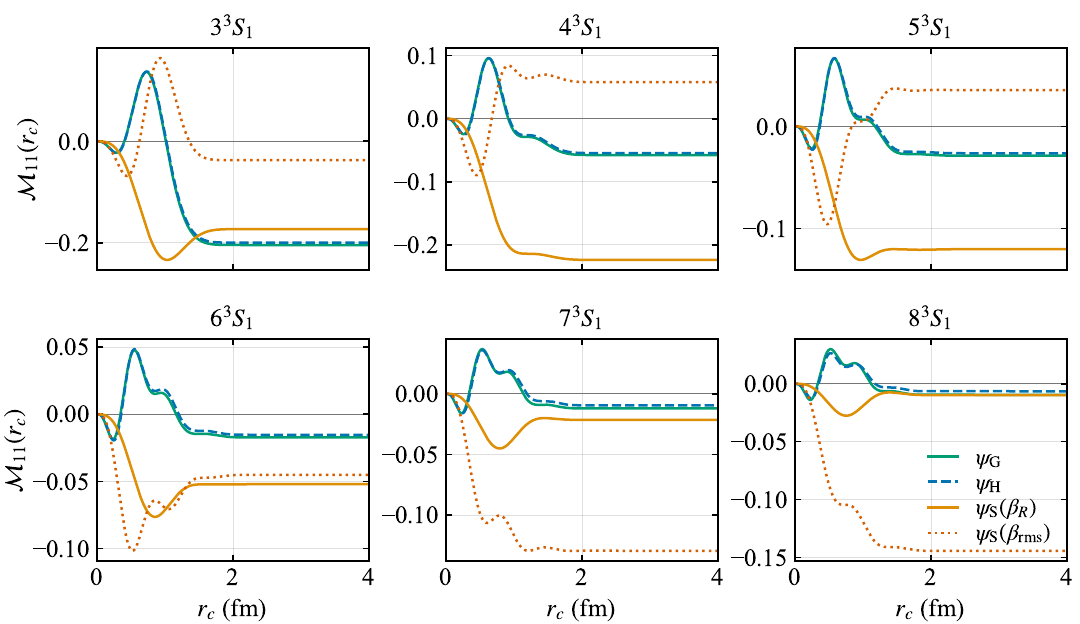}
\caption{Accumulated partial-wave amplitude of $n^{3}S_{1}\to D\bar{D}^{*}$ at $\gamma=1$, for $n=3$ through $n=8$, from the piece of the initial radial function inside $r_{c}$. The final value of each curve is the amplitude $\mathcal{M}_{11}$. The final state and the range of $r_{c}$ are the same in every panel.}
\label{fig:cutoff}
\end{figure*}

This sensitivity is shown in the other two panels of Fig.~\ref{fig:integrand} which are the integrand \(K_{11}(r)R(r)r^{2}\) at \(4S\) and \(8S\), and the area under each curve is \(\mathcal{M}_{11}\). At \(4S\), the integrands of \(\psi_{\mathrm{G}}\) and \(\psi_{\mathrm{H}}\) change sign near \(0.26~\mathrm{fm}\), so the areas on the two sides cancel. The integrand of \(\psi_{\mathrm{S}}(\beta_{R})\) stays negative, because its first node, at \(1.22~\mathrm{fm}\), lies on the \(r^{\mathrm{zero}}_{1}\) of the kernel and produces no opposing area. For \(\psi_{\mathrm{S}}(\beta_{\mathrm{rms}})\) the positive area lies farther out than that of \(\psi_{\mathrm{G}}\), and differs in the sign of the amplitude. At \(8S\) the \(\beta_{R}\) integrand has shrunk to a small piece, while the inner negative piece of \(\psi_{\mathrm{S}}(\beta_{\mathrm{rms}})\) is not cancelled and the amplitude stays large. The behavior of the integrand and the sensitivity of the node effects are explained but not clear. To make them visible, the amplitude is written as the running integral,
\begin{equation}
\mathcal{M}_{11}(r_{c})
=\int_{0}^{r_{c}}K_{11}(r)\,R(r)\,r^{2}\,dr.
\label{eq:running}
\end{equation}
Figure~\ref{fig:cutoff} shows the accumulation for \(n^{3}S_{1}\to D\bar{D}^{*}\) channel. The final state and the range of \(r_{c}\) are the same in every panel, so \(K_{11}(r)\) is common to the four radial functions. The slope at a given \(r\) is the integrand \(K_{11}(r)R(r)r^{2}\) at that radius. The value of the right plateau is the final amplitude.

At \(3S\), on the \(D\bar{D}^{*}\) channel, \(r^{\mathrm{zero}}_{1}=2.05~\mathrm{fm}\) and \(r_{98}=1.65~\mathrm{fm}\). The kernel keeps one sign out to that zero point. The first nodes of \(\psi_{\mathrm{G}}\) and \(\psi_{\mathrm{S}}(\beta_{R})\) lie before that zero point. The accumulated amplitude of \(\psi_{\mathrm{G}}\) crosses zero, while that of \(\psi_{\mathrm{S}}(\beta_{R})\) does not. The difference comes from the precise node position. The first node of \(\psi_{\mathrm{G}}\) at \(0.28~\mathrm{fm}\) lies before the lowest point of the \(3S\) weight in Fig.~\ref{fig:integrand}, and that of \(\psi_{\mathrm{S}}(\beta_{R})\) at \(1.03~\mathrm{fm}\) lies on it. The accumulated amplitude turns back at the corresponding node position in Fig.~\ref{fig:cutoff}. The final amplitudes at \(\gamma=1\) are therefore \(-0.173\) and \(-0.204\), and the partial widths are \(28.6~\mathrm{MeV}\) and \(38.0~\mathrm{MeV}\) in Table~\ref{tab:wcmp} and \ref{tab:wgem}. The first node of \(\psi_{\mathrm{S}}(\beta_{\mathrm{rms}})\) at \(0.44~\mathrm{fm}\) lies farther than that of \(\psi_{\mathrm{G}}\). The farther node cancels less of the accumulated amplitude, so the final amplitude is \(-0.037\), against \(-0.204\) for \(\psi_{\mathrm{G}}\).

At \(4S\), on the \(D\bar{D}^{*}\) channel, \(r^{\mathrm{zero}}_{1}=1.20~\mathrm{fm}\) and \(r_{98}=1.74~\mathrm{fm}\). The first node of \(\psi_{\mathrm{G}}\) at \(0.26~\mathrm{fm}\) lies before that zero point. The first node of \(\psi_{\mathrm{S}}(\beta_{R})\) at \(1.22~\mathrm{fm}\) lies on the zero point as discussed before, so the accumulated amplitude of \(\psi_{\mathrm{S}}(\beta_{R})\) does not turn back and the final width is very large as \(84.0~\mathrm{MeV}\) in Table~\ref{tab:wcmp}. The first node of \(\psi_{\mathrm{S}}(\beta_{\mathrm{rms}})\) at \(0.45~\mathrm{fm}\) lies before the zero point. Its accumulated amplitude crosses zero, and the final amplitude is \(+0.058\), differing in sign of the amplitude of \(\psi_{\mathrm{G}}\). The partial width happens to be \(5.6~\mathrm{MeV}\) against \(5.3~\mathrm{MeV}\), so a close width does not imply the precision of calculation.

At \(5S\), on the same channel, the first node of \(\psi_{\mathrm{S}}(\beta_{R})\) at \(1.45~\mathrm{fm}\) lies beyond \(r^{\mathrm{zero}}_{1}=0.97~\mathrm{fm}\) and inside \(r_{98}=1.63~\mathrm{fm}\). The accumulated amplitude does not turn back early till the \(r^{\mathrm{zero}}_{1}\) and the first node, and stays negative. The final amplitude is \(-0.120\) for \(\psi_{\mathrm{S}}(\beta_{R})\) against \(-0.029\) for \(\psi_{\mathrm{G}}\), and the partial width is \(30.5~\mathrm{MeV}\) against \(1.7~\mathrm{MeV}\). At \(6S\) the node at \(1.76~\mathrm{fm}\) lies at the edge of \(r_{98}=1.78~\mathrm{fm}\) and beyond \(r^{\mathrm{zero}}_{1}=0.85~\mathrm{fm}\). The accumulated amplitude no longer relies on the first node position, rather the behavior of decay kernel only. From \(7S\) the first node of \(\psi_{\mathrm{S}}(\beta_{R})\) lies outside \(r_{98}\) on \(D\bar{D}^{*}\). The node as \(2.21~\mathrm{fm}\) is outside \(r_{98}=1.75~\mathrm{fm}\) at \(7S\), and the node as \(2.78~\mathrm{fm}\) is outside \(r_{98}=1.73~\mathrm{fm}\) at \(8S\). The node no longer contributes, and the final amplitude is the piece of the radial function inside the node. From \(7S\) the first node of \(\psi_{\mathrm{S}}(\beta_{\mathrm{rms}})\) remains inside \(r_{98}\) and moves out to \(0.60~\mathrm{fm}\) and \(0.71~\mathrm{fm}\), against \(0.23~\mathrm{fm}\) and \(0.22~\mathrm{fm}\) for \(\psi_{\mathrm{G}}\). \(\psi_{\mathrm{S}}(\beta_{\mathrm{rms}})\) keeps the root-mean-square radius of \(\psi_{\mathrm{G}}\), but the shift of the first node accumulates errors and leaves the final amplitudes as large as \(-0.129\) and \(-0.144\), against \(-0.012\) and \(-0.010\). 

\section{Summary and Conclusions}
\label{sec:conclusion}

The open-flavor partial width follows where the first node of the initial radial function lies on the decay kernel. The screened Godfrey--Isgur Hamiltonian is solved for the charmonium spectrum, and four radial functions are compared: the Gaussian expansion $\psi_{\mathrm{G}}$, the harmonic-oscillator expansion $\psi_{\mathrm{H}}$, and the single effective oscillators $\psi_{\mathrm{S}}(\beta_{R})$ and $\psi_{\mathrm{S}}(\beta_{\mathrm{rms}})$. The spectrum fixes $\psi_{\mathrm{H}}$ at $\beta=0.30~\mathrm{GeV}$ and $N_{\max}=32$, where the mass and the radius agree with $\psi_{\mathrm{G}}$ through the $8S$ level. The oscillator scales $\beta_R$ and $\beta_{\mathrm{rms}}$ are fixed by the root-mean-square radius determined with $\psi_{\mathrm{G}}$. These functions are applied to the $^3P_0$ partial widths in the six ground channels. The widths differ mainly through the radial functions, and that difference leads to a detailed and systematic analysis of the node effect.

This analysis starts with the behavior and the first-node position of the four radial functions. $\psi_{\mathrm{G}}$ and $\psi_{\mathrm{H}}$ lie together, with the first node at small $r$ while the radius grows. $\psi_{\mathrm{S}}(\beta_{R})$ carries the first node much farther out, at a much larger radius. $\psi_{\mathrm{S}}(\beta_{\mathrm{rms}})$ matches the radius of $\psi_{\mathrm{G}}$ but not the first node position. The radial function enters the width through the decay kernel $K_{LS}(r)$, the Fourier--Bessel transform of the partial-wave factor, and a node changes the width only where that kernel has weight. On $D\bar{D}^{*}$ the weight has fallen by about $2~\mathrm{fm}$ and is negative at small $r$, so the node is compared with $r_{98}$, which encloses $98\%$ of the weight, and with $r^{\mathrm{zero}}_{1}$, where the kernel first vanishes. The integrand is that weight multiplied by $R(r)$, so a node inside $r_{98}$ turns the integrand, and the position relative to $r^{\mathrm{zero}}_{1}$ decides whether the two sides cancel. The accumulated amplitude $\mathcal{M}_{11}(r_{c})$ makes that cancellation visible: the slope at a given $r$ is the integrand, and the plateau is the final amplitude.

The accumulated amplitude on $D\bar{D}^{*}$ then shows where each first node sits. At $3S$ the kernel keeps one sign out to its first zero. The node of $\psi_{\mathrm{G}}$ lies before the lowest point of the weight, so the accumulated amplitude crosses zero, while the node of $\psi_{\mathrm{S}}(\beta_{R})$ lies on that point and the amplitude does not. The farther node of $\psi_{\mathrm{S}}(\beta_{\mathrm{rms}})$ cancels less of the accumulated amplitude. At $4S$ the $r^{\mathrm{zero}}_1$ has moved onto the node of $\psi_{\mathrm{S}}(\beta_{R})$, so the accumulated amplitude does not turn back and the width is large. The node of $\psi_{\mathrm{S}}(\beta_{\mathrm{rms}})$ still lies before that zero, and the amplitude turns back with the opposite sign to $\psi_{\mathrm{G}}$, while the partial widths remain close. A close width does not imply the precision of the calculation. At $5S$ the node of $\psi_{\mathrm{S}}(\beta_{R})$ lies beyond the $r^{\mathrm{zero}}_1$ and still inside $r_{98}$, so the accumulated amplitude stays negative and the width remains much larger than that of $\psi_{\mathrm{G}}$. At $6S$ the node reaches the edge of $r_{98}$, and the accumulation follows the decay kernel only. From $7S$ that node lies outside $r_{98}$ and no longer contributes, so the final amplitude losses reasonability. Over these levels $\psi_{\mathrm{S}}(\beta_{\mathrm{rms}})$ keeps the radius of $\psi_{\mathrm{G}}$, but its first node moves outward and accumulates errors, so the final amplitude stays large. The node effect decides the width, because the width follows where the first node lies on the kernel. For another potential, or for another $^3P_0$ operator, the kernel changes, and the same analysis of the node can be repeated.

\begin{acknowledgments}
This work is supported by the National Natural Science Foundation of China (Grant No.~12247101), 
the Fundamental Research Funds for the Central Universities (Grant No.~lzujbky-2025-jdzx07), 
the Natural Science Foundation of Gansu Province (Grant No.~25JRRA799), 
and the ``111 Center'' under Grant No.~B20063.
    
AI Usage Declaration: The initial version of the manuscript was drafted with the assistance of Grok-4.6/4.7 and subsequently revised by the authors. Data processing and visualization were carried out with Grok-4.6/4.7. The authors reviewed and edited the output as needed and take full responsibility for the content of the published article.
    
Data Availability: The numerical data is available on request from the authors.
\end{acknowledgments}

\end{document}